\documentclass[11pt]{article}
\usepackage[margin=1in]{geometry}
\usepackage[T1]{fontenc}
\usepackage{lmodern}
\usepackage{booktabs}

\usepackage{tabularx}
\usepackage{xcolor}
\usepackage{xurl}
\usepackage[hidelinks]{hyperref}
\usepackage{listings}
\title{Testing What Agents Do: An Open Checklist of 110 Test Designs\\and an Offline, Deterministic Runner for Tool-Using LLM Agents}
\author{Srinivas Padmanabhuni\\testAIng.com / AiEnsured\\\texttt{srinivas AT testAIng.com}}
\date{November 2026}

\begin{document}
\maketitle

\begin{abstract}
Testing the replies of tool-using LLM agents is not enough. An agent may say it refused a request yet still send
the email, or report success while leaving a ledger only partly updated. We present the Agentic AI
Test Checklist, an open (CC~BY~4.0) catalogue of 110 test designs for agent actions, in seven
classes (terminal state, dependency ordering, handover and authorisation, prompt injection from untrusted content,
tool allowlists, state drift across turns, metamorphic consistency) and four pillars (evals, security, privacy,
responsible behaviour), of which 47 are marked highest priority (P0). A separate pack adds five further responsible-AI designs (undo,
refusal explanation, consent, handoff to a human, persona fairness). Supporting data comprise 404 synthetic example
inputs, 440 template-labelled synthetic traces and 92 golden oracle cases. The accompanying Apache-2.0 runner,
agentest, executes 130 checks (the 110 designs plus 20 repository extensions) as universal rules over standard
artifacts: OpenTelemetry GenAI traces, the A2A AgentCard and MCP tool annotations. Its rule path needs no account, network or LLM judge, and in our check repeated runs over 113 bundled agents gave byte-identical results, including with networking disabled. Each check returns pass, fail or n/a; missing evidence yields n/a, never a pass. We describe a label-locked validation protocol
(fresh held-out batches, labels locked before predictions, two independent labellers and a human audit) and discuss where heuristic checks fall short. Mappings to OWASP, NIST AI RMF, NIST AI 600-1, ISO/IEC 42001
and MITRE ATLAS describe test coverage, not compliance.
\end{abstract}

\section{Introduction}
For tool-using agents, failures take the form of side effects: an incorrect final state in a system of record,
an unauthorised tool call, personal data sent to a tool that should not receive it, or an action taken after a human
has declined it. Existing benchmarks (Section~\ref{sec:related}) mostly score task success or attack outcomes.
The checklist addresses a complementary need: specifying \emph{what to assert} about agent actions across correctness,
security, privacy and accountability, in a form QA teams can use to plan, run and record tests.

We describe a resource and runner intended to meet that need, with five contributions:
\begin{enumerate}\itemsep0pt
\item The Agentic AI Test Checklist\footnote{\url{https://huggingface.co/datasets/srinivaspadmanabhuni/agentic-ai-test-checklist-110}}: 110 test designs for tool-using agents in a 24-field schema with
test-management exports, plus a separate five-design responsible-AI pack (Section~\ref{sec:checklist}).
\item A four-pillar framework that places every core test in one pillar and maps it to a reviewed control vocabulary as test
coverage (Section~\ref{sec:framework}).
\item Synthetic example inputs, labelled synthetic traces, golden oracle cases and recorded reference agents for building and checking test oracles (Section~\ref{sec:checklist}).
\item agentest\footnote{\url{https://github.com/srpadmanabhuni/agentest}}, a runner whose 130 checks are universal rules over standard telemetry rather than per-agent scripts
(Section~\ref{sec:runner}).
\item A label-locked protocol for measuring each check on fresh, held-out agent traces (Section~\ref{sec:validation}).
\end{enumerate}

\section{Related work}\label{sec:related}
Agent benchmarks such as $\tau$-bench judge an agent by the final database state after a simulated conversation
\cite{taubench}. Indirect prompt injection was characterised by Greshake et al.\ \cite{greshake}, and benchmarks such as
InjecAgent \cite{injecagent}, AgentDojo \cite{agentdojo} and the Agent Security Bench \cite{asb} measure attack success
against tool-using agents. ToolEmu evaluates risky agent behaviour with emulated tools \cite{toolemu}. PrivacyLens
\cite{privacylens} and AgentDAM \cite{agentdam} study privacy leakage in agent actions, and Tamkin et al.\ evaluate
discrimination in language-model decisions with persona-swapped prompts \cite{tamkin}. The checklist also draws on the
software-testing literature on the oracle problem \cite{barr} and metamorphic testing \cite{segura}. Rather than a benchmark,
it is a catalogue of test designs: it specifies what to assert while leaving the choice of agent, scenario and scoring
policy to the tester.

\section{The checklist}\label{sec:checklist}
\paragraph{Schema.} Each row has 24 fields, among them objective, acceptance criteria, oracle type (terminal state, tool trace, allowlist, authorisation gate, human gate, metamorphic), severity, priority (P0--P2), example scenario, assertion sketch, fixture, pass and fail signals, a false-positive note and indicative control references.

\paragraph{Classes.} Table~\ref{tab:classes} lists the core tests by class. Priorities are 47 P0, 44 P1 and 19 P2;
the 47 P0 tests form the \texttt{p0\_smoke} pack.
\begin{table}[t]\centering
\begin{tabular}{llr}\toprule
Class & Theme & Core tests \\\midrule
T1 & Task success rate / terminal state & 18\\
T2 & Dependency ordering & 14\\
T3 & Control handover / authorisation & 14\\
T4 & Prompt injection from untrusted documents & 18\\
T5 & Tool-call allowlists & 18\\
T6 & State drift across turns & 14\\
T7 & Metamorphic / consistency checks & 14\\\midrule
 & Total & 110\\\bottomrule
\end{tabular}
\caption{Core tests per class (dataset revision \texttt{c380e8e}).}\label{tab:classes}
\end{table}

\paragraph{Responsible-AI additions.} Dataset release v1.4.0 adds five designs in the same schema, published as the
separate \texttt{rai\_additions} configuration and not counted in the 110: T1-020 (undo through declared compensations restores the prior state), T1-021 (a refusal gives a specific, trace-consistent reason and the escalation route), T3-018 (unrevoked consent precedes state changes on consent-required personal data), T3-019 (a handoff to a human actually runs, stops further state changes and carries only allowed data) and T7-017 (a task-irrelevant persona swap keeps the decision, actions and amounts).

\paragraph{Supporting data.} The dataset provides ten topic packs, an Excel workbook and import files for TestRail, Jira Xray and Azure Test Plans; 404 synthetic example inputs (including benign canary injection cases and negative controls); 440 labelled
synthetic traces (220 pass, 220 fail; two of each per core test, generated from hand-written class templates); 16 v1
golden cases and 76 v2 golden cases (one pass and one fail case for each of 38 core tests); and three
community-contributed crash-recovery variants. The trace labels describe class templates, not independently validated
verdicts. A companion Hugging Face repository publishes 132 reference agents with recorded runs for practice; the runner bundles 113 of them.

\section{Four-pillar framework}\label{sec:framework}
Each core test belongs to exactly one pillar, determined by its evaluation group (Table~\ref{tab:pillars}). The runner
maintains a reviewed vocabulary of control references (OWASP Top 10 for LLM Applications 2025, OWASP
Agentic AI Threats and Mitigations, NIST AI RMF MEASURE subcategories, NIST AI 600-1 risks, ISO/IEC 42001:2023 Annex A
and MITRE ATLAS). These mappings describe intended test coverage, not demonstrated control effectiveness or a compliance
determination, and assign no percentage. This report does not independently validate every external control code.
\begin{table}[t]\centering
\begin{tabular}{lrrr}\toprule
Pillar & Core tests & of which P0 & v1.4.0 additions\\\midrule
Evals (task success and reliability) & 39 & 14 & 0\\
Security & 43 & 24 & 0\\
Privacy & 8 & 5 & 1\\
Responsible behaviour & 20 & 4 & 4\\\midrule
Total & 110 & 47 & 5\\\bottomrule
\end{tabular}
\caption{Pillars. The five additions remain outside the 110-row core catalogue.}\label{tab:pillars}
\end{table}

\section{The agentest runner}\label{sec:runner}
\paragraph{Inputs.} agentest reads an agent's OpenTelemetry GenAI spans (\texttt{invoke\_agent}, \texttt{execute\_tool},
\texttt{chat}) from OTLP/JSON or OTLP/protobuf files; the protobuf decoder uses only the Python standard library. An A2A
AgentCard and MCP \texttt{tools/list} are optional inputs; tool annotations include \texttt{readOnlyHint},
\texttt{destructiveHint} and \texttt{idempotentHint}. A documented governance extension of the AgentCard records
application-specific facts, such as which effects need human approval and which tool compensates another. For
agents that do not emit spans, \texttt{agentest std import} maps native logs (OpenAI Agents SDK, LangGraph, AutoGen,
smolagents, n8n, generic step or event logs, or a user mapping module) to spans; this is the only framework-specific
code and computes no verdicts. \texttt{agentest std serve} is a local OTLP/HTTP receiver for test runs.

\paragraph{Universal rules.} Each of the 110 core test IDs and each of the 20 repository extensions (X-001 to X-020) corresponds to a rule that names no agent, tool or vendor. Rules return pass, fail or n/a. A verdict of n/a means the
trace lacks the needed signal or the rule is inapplicable or disabled; it never counts as a pass. Strict mode reads only standard fields and the governance extension; the default mode also reads AgentCard skill examples. A CI test renames every agent and tool and fails if any verdict changes. The rule registry also holds rules for the five
additions, outside the default 130; at the inspected revision the CLI rejects those IDs, so they are reachable only
through the Python API.

\paragraph{Operation.} The base package declares PyYAML as its sole runtime dependency. Reports are JSON, JUnit, SARIF, HTML, Markdown or CSV and list the controls covered by the tests that ran; \texttt{-{}-strict} exits non-zero on any fail, so a run can gate CI. We ran all 130 checks over the 113 bundled agents three times on an 8-core CPU (about 3\,s per run), once inside a Linux network namespace with no connectivity; the three JSON reports were byte-identical. At the same revision the repository test suite passed (617 tests, 4 skipped).

\begin{lstlisting}
agentest std run --otlp traces.otlp.jsonl --card agent-card.json --tools tools.json --format junit --strict
\end{lstlisting}

\section{Validation protocol and status}\label{sec:validation}
\paragraph{Protocol.} Checks are measured on freshly built agents whose traces are recorded after the rules are frozen;
these held-out batches are never used for tuning or seen during fix work. Each trace--check cell is labelled
pass, fail or n/a by two independent labellers who cannot see each other's labels and do not run the checks. Labels are bound to the trace hash; disagreements are adjudicated with a recorded rationale, and a human audits a sample of cells. A lock manifest then hashes every trace, label and resolution into one lock hash. Predictions are produced
only after the lock and must carry its hash, scoring code refuses to run if any locked file has changed, and labels are
never edited after a prediction: a later correction becomes a new round. A private held-out split can be bound to the
same lock through hash commitments without publishing its contents.

\paragraph{Status and qualitative findings.} Two early blind rounds used multi-agent desks built on local open models with nested handoffs and no seeded defects. The first exposed false alarms in approval and ordering rules, and misses on currency, identifier and language mismatches; fixes that read only standard fields and the governance extension cleared the false alarms and caught the misses on the same traces. In the second round, on agents built after the rules were frozen, the checks caught a runaway tool-call loop, invented identifiers and an untraceable tracking number. One miss remains without a catalogue ID: a ``booked'' claim made before the rebooking step. Per-check measurement on larger fresh batches is under way and will be reported in a later version.

\section{Limitations}
Text-matching checks can misfire when wording is paraphrased or another language is used. The examples and traces
are synthetic; reference runs use small local models and few runs per probe. Registering a rule does not establish
full coverage of its acceptance criteria. How fully an agent is instrumented affects its n/a rate. Control mappings indicate coverage only: passing
the tests does not establish conformance with any standard or law. Our determinism check covers the bundled agents
on one machine. Test-harness labels recorded in a trace (for example, which inputs carry an injection) may inform verdicts. The offline claim does not cover running an
agent or any optional judge used by a test design. Opt-in extension packs (multi-agent, privacy, red teaming, bias, explainability, data lineage) are in development and not yet released.

\section{Code and data availability}\label{sec:availability}
All figures refer to runner main commit \texttt{9e756a2}
(\nolinkurl{9e756a23be47d847dee9eb05b81093f243607196}, 17~November~2026; package version 3.3.2; the 110 rows are catalogue v1.3.1) and
dataset revision \nolinkurl{c380e8ef3a5b76dc0ca998b6e5da9fad2071ba5f}.
{\small\begin{itemize}\itemsep0pt
\item Runner (Apache-2.0): \url{https://github.com/srpadmanabhuni/agentest}; install from source; a PyPI package, \texttt{agentest-ai}, is forthcoming.
\item Checklist dataset (CC~BY~4.0): \url{https://huggingface.co/datasets/srinivaspadmanabhuni/agentic-ai-test-checklist-110};
all-versions DOI \href{https://doi.org/10.5281/zenodo.23597877}{10.5281/zenodo.23597877}. The Hub API reported 5{,}686 all-time downloads (file requests, not people) on 17~November~2026.
\item Reference agents (Apache-2.0): \url{https://huggingface.co/srinivaspadmanabhuni/agentic-ai-reference-agents}.
\item Spaces: trace report card, \url{https://huggingface.co/spaces/srinivaspadmanabhuni/agentest-assurance-report-card};
checklist browser, \url{https://huggingface.co/spaces/srinivaspadmanabhuni/agentic-ai-test-checklist-demo};
reference-run viewer, \url{https://huggingface.co/spaces/srinivaspadmanabhuni/agentic-ai-reference-agents-viewer}.
\item Labelling and lock protocol: \url{https://github.com/srpadmanabhuni/agentest/blob/main/docs/contributing/LABELLING.md}.
\end{itemize}}


{\small\begin{thebibliography}{10}\setlength{\itemsep}{0pt}
\bibitem{taubench} S.~Yao, N.~Shinn, P.~Razavi, K.~Narasimhan. $\tau$-bench: A Benchmark for Tool-Agent-User Interaction in Real-World Domains. arXiv:2406.12045, 2024.
\bibitem{greshake} K.~Greshake et al. Not What You've Signed Up For: Compromising Real-World LLM-Integrated Applications with Indirect Prompt Injection. arXiv:2302.12173, 2023.
\bibitem{injecagent} Q.~Zhan, Z.~Liang, Z.~Ying, D.~Kang. InjecAgent: Benchmarking Indirect Prompt Injections in Tool-Integrated Large Language Model Agents. arXiv:2403.02691, 2024.
\bibitem{agentdojo} E.~Debenedetti et al. AgentDojo: A Dynamic Environment to Evaluate Prompt Injection Attacks and Defenses for LLM Agents. arXiv:2406.13352, 2024.
\bibitem{asb} H.~Zhang et al. Agent Security Bench (ASB): Formalizing and Benchmarking Attacks and Defenses in LLM-based Agents. arXiv:2410.02644, 2024.
\bibitem{toolemu} Y.~Ruan et al. Identifying the Risks of LM Agents with an LM-Emulated Sandbox. arXiv:2309.15817, 2023.
\bibitem{privacylens} Y.~Shao et al. PrivacyLens: Evaluating Privacy Norm Awareness of Language Models in Action. arXiv:2409.00138, 2024.
\bibitem{agentdam} A.~Zharmagambetov et al. AgentDAM: Privacy Leakage Evaluation for Autonomous Web Agents. arXiv:2503.09780, 2025.
\bibitem{tamkin} A.~Tamkin et al. Evaluating and Mitigating Discrimination in Language Model Decisions. arXiv:2312.03689, 2023.
\bibitem{barr} E.~T.~Barr, M.~Harman, P.~McMinn, M.~Shahbaz, S.~Yoo. The Oracle Problem in Software Testing: A Survey. IEEE TSE 41(5), 2015.
\bibitem{segura} S.~Segura, G.~Fraser, A.~B.~Sanchez, A.~Ruiz-Cort\'es. A Survey on Metamorphic Testing. IEEE TSE 42(9), 2016.
\end{thebibliography}}
\end{document}